# Clogging-free particle separation in a deterministic lateral displacement device

Vyacheslav R. Misko [a], Wim De Malsche [a], Marianne Fillet [b], Elahe Naghdi [a]

[a] *µFlow group, Department of Chemical Engineering, Vrije Universiteit Brussel, 1050 Brussels, Belgium*
[b] *Laboratory for the Analysis of Medicines (LAM), Department of Pharmacy, CIRM, University of Liege, Liège 4000, Belgium*

## Abstract

The deterministic lateral displacement (DLD) method has demonstrated high efficiency in separating colloids and bio-cells across a wide range of sizes – from nanometers to millimeters – as well as shapes and flexibilities. Despite its outstanding advantages, such as continuous operation, high throughput, and enhanced resolution, the drawback of clogging remains a major challenge that restricts the technique performance. Clogging can adversely impact separation efficiency, particularly in the presence of high concentrations of particles and at high flow rates. In this study, a modified DLD array is presented, as a model system, that substantially reduces the risk of clogging while maintaining high separation efficiency. The proposed approach is based on a modification of DLD pillar design, and its efficiency is demonstrated in simulations using numerical solution of the Langevin equations of motion.

# I. Introduction

Synthetic and natural colloidal substances, including macromolecules, polymers, and particles have become the core of several scientific and engineering domains. Their applications in agriculture [1], food industry [2], supercapacitors [3], photovoltaics [4], cosmetics [5] to vaccines [6], drug delivery [7], disease diagnostics, and therapy [8,9] are manifold. Most of these applications require a specific population of colloids with uniform properties (e.g., size, shape, and charge). However, high polydispersity is an inherent characteristic of colloidal systems, while the complexity of biological matrices additionally necessitates the implementation of a separation step.

Conventional methodologies, such as centrifugation, filtration, precipitation, solvent addition, chromatography, and ultracentrifugation, have been employed for the separation of micron-, submicron-, and nanoscale colloids [10]. In recent years, advancements in microfabrication technology have led to the emergence of microfluidic methodologies for various separation approaches [11–13]. This development includes not only the miniaturization of conventional techniques into microfluidic platforms but also has introduced new methodologies drawing upon the intrinsic advantages of microfluidics, such as acoustofluidics [14–16], interstitial flow [17,18], and deterministic lateral displacement (DLD). Compared to the traditional methods, microfluidic technologies provide simple and efficient approaches, characterized by reduced reagent and sample consumption, lower cost, and minimized manual sample handling. Furthermore, they facilitate the integration of diverse techniques into a single device.

The DLD method was originally developed as a passive separation technique in 2004 for the separation of spherical particles [19]. Since then, the DLD technique has been extensively used to separate millimeter [20], micrometer [21–24], and sub-micrometer [19] sized particles. In addition to its application in the analysis of non-biological colloids [25,26] , the technique has been extensively employed for the characterization and purification of complex pharmaceutical and biological matrices by separating diverse bio-colloidal species, including extracellular vesicles [27], trypanosomes [28], viral particles [29] , and bacteria [30], as well as bio-cells such as white blood cells [23] and red blood cells [31].

Subsequently, the method was combined with additional power input, such as AC and DC dielectrophoresis [22,32,33], acoustics [34], and gravity [35], to develop sophisticated active separation methods. The DLD method enables separate particles based on their size, shape, and flexibility under continuous flow conditions, allowing for high-throughput processing with high resolution (~10 nm) [36].

Separation devices using the DLD method have been successfully developed to separate colloids, charged particles, and even externally driven vortices in nanostructured superconductors, according to their physical properties, such as the interaction length and strength, diffusivity, and mass [37]. This objective was achieved by employing specially designed arrays of asymmetric potential hills or walls as DLD pillars. Another example of a DLD device with potential walls as pillars was demonstrated recently [38] for the separation of active particles (i.e., self-propelled Janus particles) and motile sperm cells based on their motility. Key elements of these methods will be employed in the present study.

The DLD skeleton is composed of an array of pillars (also called “posts” in technological applications) arranged in a specific pattern and tilted at a small angle with respect to the direction of the flow injected via a microchannel, generating distinct flow streamlines, as illustrated in Fig. 1. The separation is achieved by distinguishing the particle trajectories according to their dimensions relative to a size threshold, known as the critical cutoff diameter, $D_{\mathrm{C}}$, that is determined by the geometric characteristics of the pillar array, including the pillar shape, orientation, tilting angle, and inter-pillar spacing. The experimental data obtained using rigid particles and circular pillars yielded a predictive expression for $D_{\mathrm{C}}$ [33,39]:

$$D_{\mathrm{c}} = 1.4 \, G \left( \frac{\Delta\lambda}{\lambda} \right)^{0.48} \tag{1}$$

where $G$ is the gap between the pillars, $\lambda$ is the center-to-center spacing between the adjacent pillars, and $\Delta\lambda$ is the shift relative to the previous row (see Fig. 1B).

Particles with a diameter smaller than $D_{\mathrm{C}}$ flow following zigzag-shaped trajectories, in the same overall direction of the main channel flow. This phenomenon is referred to as the zigzag mode. In contrast, particles larger than $D_{\mathrm{C}}$ are guided by the rows of pillars, resulting in lateral displacement into the subsequent streamline. The occurrence of multiple successive deflections along the length of the microchannel causes particles of a given size to progressively migrate toward one side of the channel, leading to the formation of a discrete particle population. This regime is referred to as the displacement mode.

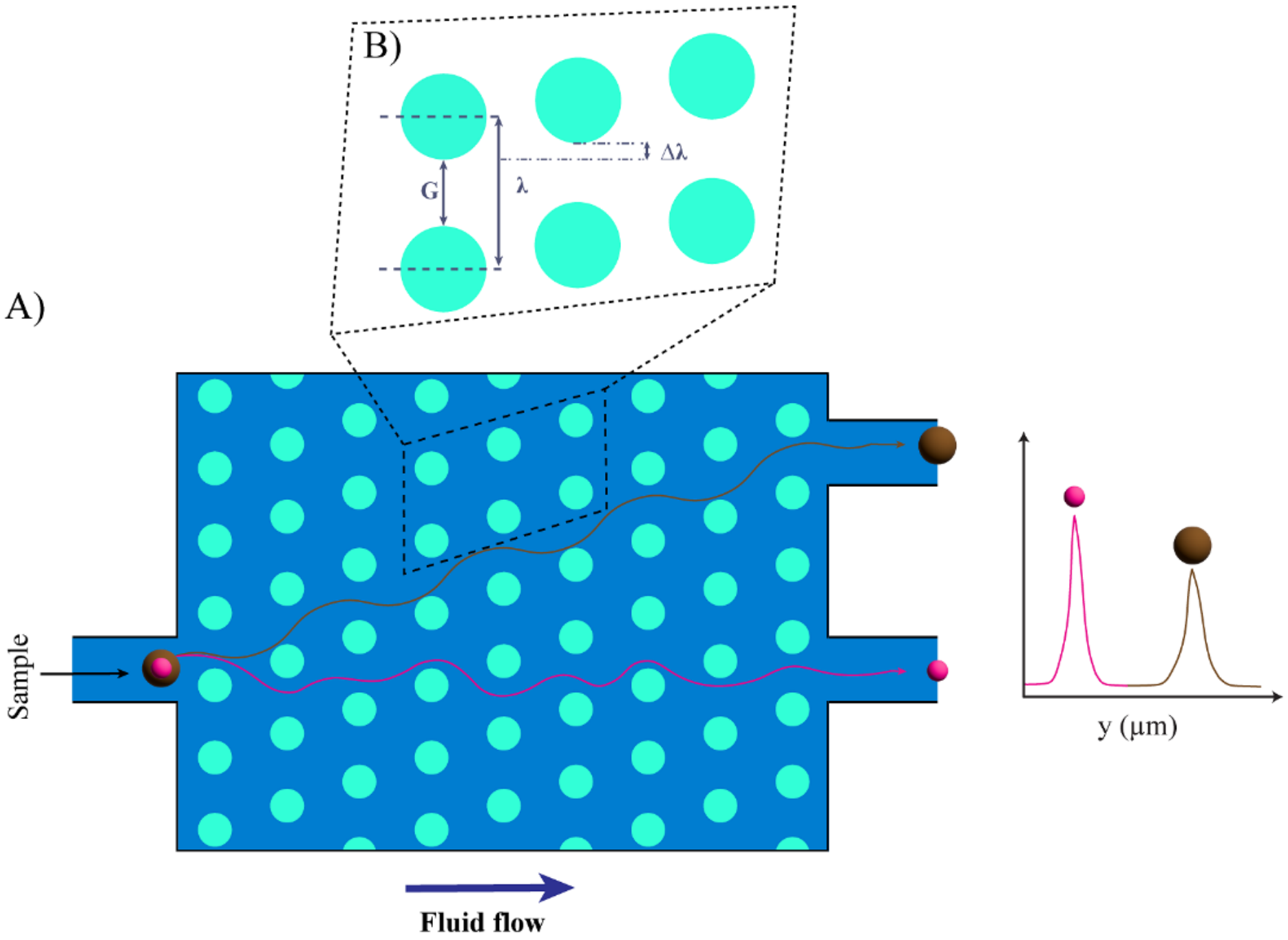

Fig. 1. A) Top view of a classical DLD microfluidic device. Particles with a diameter smaller than $D_C$ follow the initial streamline in the fluid flow (zigzag mode), shown by the purple particle trajectory. Particles larger than $D_C$ do not fit within the stream adjacent to the pillar and are displaced into the subsequent stream, shown by the green particle trajectory, B) Geometric details: $G$ is the gap size, $\lambda$ is the inter-pillar distance, and $\Delta\lambda$ is the row shift.

The separation performance of a DLD device is evaluated according to a set of critical parameters, the threshold value $D_C$, separation efficiency, and clogging rate. However, the implementation of DLD technology in practice has been effectively hindered by clogging, which has attracted substantial research attention. Clogging often occurs in the gaps between the pillars, where it disrupts the streamlines and markedly reduces the separation efficiency of colloids over time. This issue becomes more pronounced in the separation of submicron and nanosized colloids, due to the extremely small $D_C$ (and thus the role of fluctuations in size and shape of particles becomes increasingly important).

One can intuitively guess that clogging can be reduced by increasing the gap between the pillars. Indeed, then oversized or irregular-shaped particles can easily pass through the DLD array. However, this approach is constrained by the resulting alterations in $D_C$ [see Eq. (1)] meaning the loss of separation accuracy. The pillar profile employed in the microfluidic device has also been demonstrated to influence clogging. Following the introduction of DLD using cylindrical pillars with circular cross-section, a range of alternative shapes have been investigated [39], including cylinders with various cross-sections: triangular [40], I-shaped [36], airfoil-shaped [41] , diamond [42], and quadrilateral-shaped pillars [43]. However, modification of the pillar profile is insufficient to reduce the clogging risk in the event of significant dispersion in the target particle properties (e.g., shape, size, and flexibility). It also has been shown that particle jamming and clogging can occur even when the particle diameter is smaller than the DLD gap, at certain sufficiently high particle densities. Despite the attainment of some improvements, the clogging issue remains a major challenge hindering the widespread and commercial application of the technique.

It is worth noting that the above shape modifications refer to a pillar profile, i.e., the shape of a pillar cross-section: pillars remain cylinders but with bases other than circular. These modifications have been shown to reduce the hydrodynamic resistance of the DLD array and enhance the flow rate that can result in a suppression of many-particle clogging. However, these modified pillars have parallel walls (same as usual circular cylindrical pillars) with a constant inter-pillar gap. As a result, any oversized particle, with a diameter slightly larger than the gap (due to size fluctuations) is unable to pass and will be clogged.

In the present study, we address the fundamental question of how to reduce or avoid clogging even in cases when large or irregular-shaped particles block DLD arrays. The proposed solution implies modifying the size of DLD pillars along the height of a pillar, considering pillars with a varying cross-section diameter. In other words, the introduced configuration consists of arrays with *varying inter-pillar gap*. The hypothesis is that, in the proposed DLD device, particles with a regular shape and low size dispersion, such that all these particles all fit between the pillars, explore the minimum gap, as if the pillars were cylindrical. However, when a particle with an irregular shape or a diameter large than the minimum gap attempts to passe through the DLD array, it explores a *larger gap*, where the diameter of the pillars decreases. Accordingly, an irregular-shaped and oversized particle passes through the DLD array avoiding clogging, similarly to regular particles. The following demonstrations illustrate this effect and explain how particles select the appropriate gap, i.e., regular particles pass through the minimum gap and only larger particles, that do not fit through this gap, explore a larger gap. It is important that this methodology allows to maintain the separation efficiency through self-adjustment in response to variations in particle diameter, as shown below.

## II. Model

We consider an array of pillars with a varying diameter of the cross-section along the height of the pillar, i.e., in the $z$-direction, arranged in a DLD structure. The most common shapes with varying cross-section include paraboloid-shaped pillars of different height, as depicted in Figs. 2A, B. Note that DLD arrays with attractive parabolic potentials (i.e., potential wells) were recently used [38] for the separation of self-propelled Janus particles and motile sperm cells based on motility. Here, we employ paraboloid-shaped hills that act as *repulsive potentials*. An alternative design is a truncated-cone pillar, as shown in Fig. 2C. This configuration is the simplest shape with a constant slope of the walls along the entire height of the pillar. This pillar design also offers technological feasibility in terms of fabrication and ease of implementation.

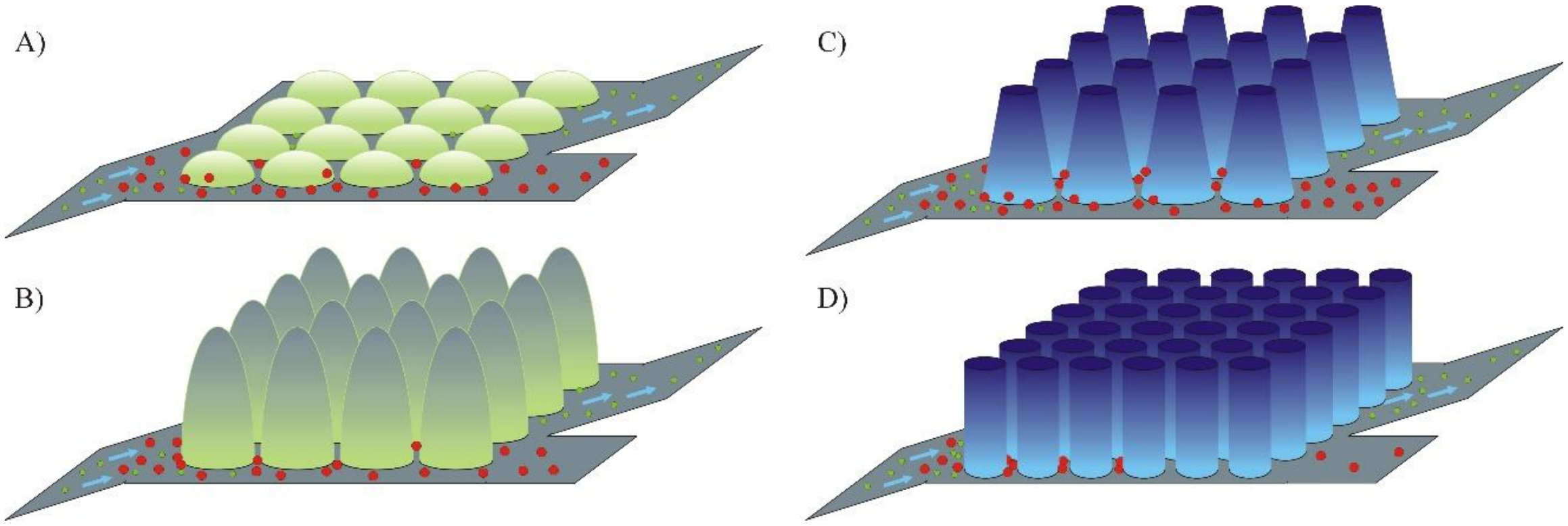

Fig. 2. Different designs of deterministic lateral displacement (DLD) arrays with pillars in shape of: A) paraboloids, short pillars ($f_p$ ~ 0.5); B) paraboloids, long pillars ($f_p$ ~ 3.0); C) truncated cones ($f_p$ ~ 3.0); and D) cylinders. Here $f_p$ is the pillar strength that characterizes an average repulsion force of a pillar.

The key difference between these two designs is in the slope of the pillar walls. For paraboloid-shaped pillars (Figs. 2A, B), the slope $\gamma$ changes from $\pi/2$ (at the pillar base) to 0 (at the top) while for truncated-cylinder pillars (Fig. 2C), the slope is constant:

$$\gamma = \tan^{-1}\left(\frac{h}{r_b - r_t}\right), \tag{2}$$

where $r_b$ and $r_t$ are the radii of the circular cross-section of the pillar at the base and at the top, respectively, and $h$ is the height of the pillar. The slope determines the lift force, $F_{lift}$, that elevates particles moving at the surface (Fig. 3) when they collide with a pillar,

$$F_{lift} = \cos(2\gamma - \pi/2)\, F_d, \tag{3}$$

where $F_d$ is the driving force exerted on a particle from the driving flow. Thus, for the paraboloid-shaped pillar the lift force changes from a small value at the level of the radius of the particle, $z$ =

$r_p$, then reaching the maximum value at $\gamma = \pi/4$, to 0 at the top of the pillar. For the truncated-cone pillar, the lift force is constant over the height of the pillar and is defined by Eqs. (2) and (3).

The introduction of the coordinate-dependent lift force serves to effectively reduce the 3D problem to a 2D problem, that involves effective potential instead of geometrical 3D shapes. This is a common approach that has previously been employed (see, e.g., Refs. [37,38]). Indeed, particles driven on the surface of the device, i.e., between the pillars, move in the $x$-$y$ plane, i.e., in 2D (see Fig. 3). In our model system, particles are kept near the surface by an external force, e.g., by the gravity force (for massive particles) [44–46], magnetic force (e.g., for superparamagnetic particles) [47], or by electrophoretic forces, i.e., electrostatic force for charged particles or by dielectrophoretic force [48] for neutral polarizable particles, like bio-cells or molecules. The lift force arises only when a particle collides with a pillar and cannot avoid the pillar in the $x$-$y$ plane, i.e., when the diameter of the particle is larger than the inter-pillar gap, $G$. The lift force should be larger than the force that keeps a particle near the surface, to allow this out-of-surface motion.

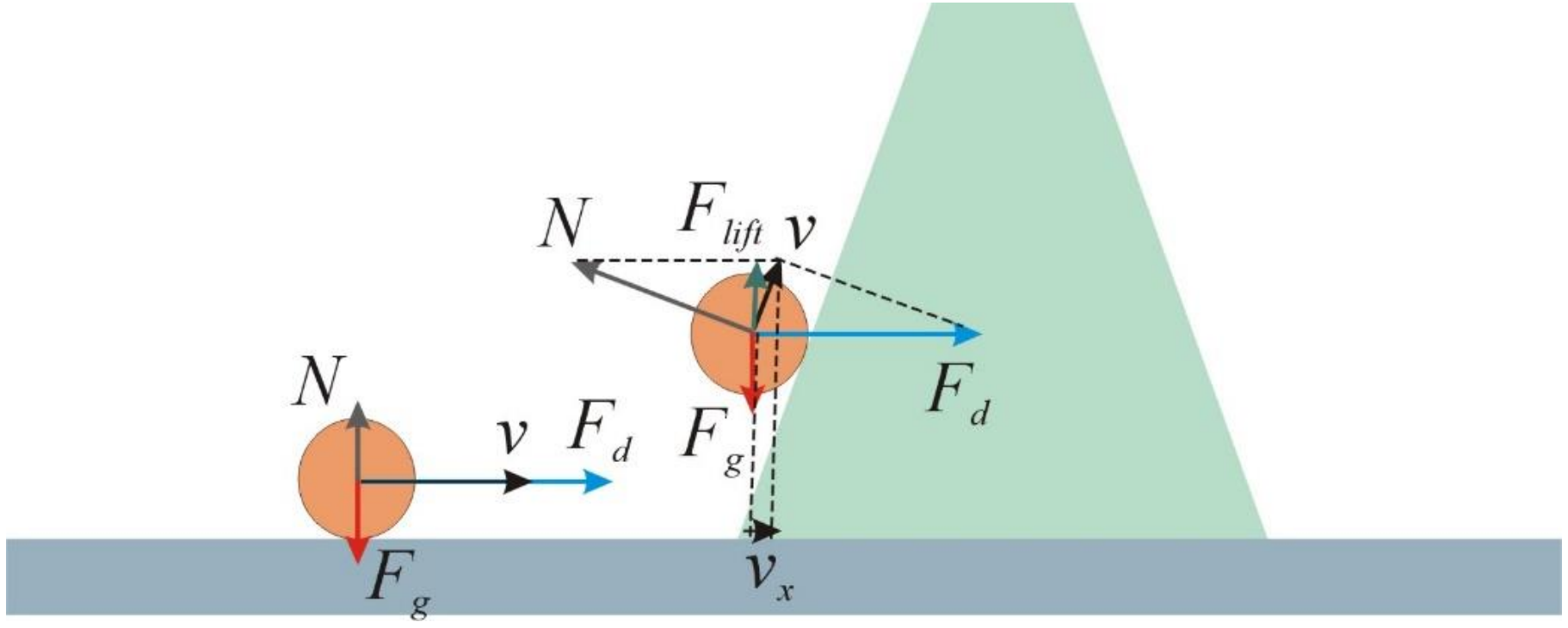

Fig. 3. Forces exerted on a driven particle moving on a flat surface or climbing a pillar. On a flat surface, a particle is driven by the driving force, $F_d$, resulting in a speed $v$ (in the overdamped regime). The gravity (or electrophoretic) force, $F_g$, is compensated by the reaction force $N$. On the inclined surface of the pillar, the reaction force is equal to $N$ with the $x$-projection, $N_x = -\partial U/\partial x$ giving rise to the lift force, $F_{lift}$, driving the particle to climb the pillar. The projection of the particle speed in 3D is determined by its $x$-component, $v_x$, in 2D. By considering the forces and particle speed projections on the $x$-$y$-plane the 3D problem is reduced to a 2D problem. The corresponding potentials are determined by the geometric shapes of the pillars, in the presence of an external uniform field normal to the surface.

When colliding with a pillar wall (see Fig. 3), the particle must explore the third dimension to be able to pass through the gap at a certain distance from the surface where the effective gap between pillars is sufficiently large. However, the particle dynamics is described in the $x$-$y$ plane by considering the velocity projections, $v_x$ and $v_y$. This is provided by the inclined surfaces of the pillar walls, that unambiguously link the $z$-component of the particle velocity to the $x$- and $y$-components. Fig. 3 illustrated the forces exerted on a driven particle moving on a flat surface or climbing a pillar.

The dynamics of driven particles immersed in a fluid is described then by a set of the overdamped Langevin equations (see Refs. [37,38] and references therein),

$$\eta \dot{x}_i = F_{d,x} - \frac{\partial U(x_i, y_i)}{\partial x_i} - \sum_{j \neq i} \frac{\partial W\left(x_i - x_j, y_i - y_j\right)}{\partial x_i} + \sqrt{2\eta T}\, \xi_x^{(i)}(t)$$

$$\eta \dot{y}_i = F_{d,y} - \frac{\partial U(x_i, y_i)}{\partial y_i} - \sum_{j \neq i} \frac{\partial W\left(x_i - x_j, y_i - y_j\right)}{\partial y_i} + \sqrt{2\eta T}\, \xi_y^{(i)}(t)$$

(4)

for $i$, $j$ running from 1 to the total number $N$ of particles. Here, $\xi_i(t) = (\xi_{i,x}(t), \xi_{i,y}(t))$ is a 2D thermal Gaussian noise with correlation functions $\langle \xi_\alpha(t) \rangle = 0$, $\langle \xi_\alpha(t) \xi_\beta(t) \rangle = 2D_T \delta_{\alpha\beta} \delta(t)$, where $\alpha, \beta = x, y$ and $D_T$ is the translational diffusion constant of a passive particle at fixed temperature (the temperature is set to $T = 0.01$ in our calculations; note that this is not an absolute temperature, but rather an effective measure of fluctuations). The potential $U$ is determined by the pillar geometric shape in the presence of external field (gravity, magnetic or electrostatic), and the inter-particle interaction potential, $W$, is chosen in this instance for elastic deformable particles [37,38]. For convenience, we also introduce the pillar strength, $f_p$, that is defined as: $f_p = U_{\text{max}}/r_b$. The quantity $f_p$ is therefore an average repulsive force exerted on a particle from the potential $U$ (note that the exact force exerted on a particle from the potentials is calculated for each particle position). All the quantities are dimensionless. The damping constant $\eta$ is set to unity, without loss of generality. The boundaries of the device (i.e., external walls, inlet and outlet channels, and the pillars) are rigid. During the collisions with the walls, particles experience inelastic interaction (due to the overdamped dynamics) and slide along the walls. The equations of motion for $N$ interacting particles, Eq. (4), are integrated numerically. We note that the dynamics of finite-size particles interacting among themselves and with the physical boundaries of the (deterministic) DLD array is thoroughly described by the Langevin Eqs. (4) where the surrounding fluid determines the overdamped regime, and the flow creates the driving force.

# III. Suppression of clogging in a DLD array

## *III.A. Paraboloid-shaped pillars*

First, we consider a DLD device with arrays of pillars in the shape of paraboloids, as illustrated in Fig. 2A. Since we focus on the effect of clogging, we consider large particles that follow the displacement mode. These particles are guided by rows of pillars forming an angle $\theta$ with respect to the direction of the particle flow. Particles that are slightly smaller than the interpillar gap, $G$, i.e., $2r_p < G$, follow the displacement mode, while particles with a diameter smaller than the threshold value, $D_{\mathrm{C}}$ [see Eq. (1)], follow the zig-zag mode.

Particles with a diameter $2r_p = G + \delta$, where $\delta$ is a small value (taken 0.01 in the simulations), do not pass through an array of cylindrical pillars and thus clog (unless the driving force is excessively large and can push elastic particles through, but this special case is not considered here). Subsequently, we replace cylindrical pillars with paraboloid-shaped pillars. To drive particles through the DLD array, a driving force $F_d = 1$ is applied. The resulting particle trajectories are presented in Fig. 4. The trajectories of particles with a diameter $2r_p = G + \delta$, driven through the DLD array of paraboloid-shaped pillars, are shown for two different pillar strengths, $f_p = 10$ (“long” pillars) and $f_p = 0.57$ (“short” pillars). In the case of long pillars, where the slope near the base is close to normal, i.e., similar to that of a cylinder, only some particles pass through the pillar array, while other particles are clogged. For the case shown in Fig. 4, approximately 40% of particles are trapped within the array.

Two typical locations of clogging can be identified (see red circles in Fig. 4): (i) at the front side of the pillars, where the particle flow splits and therefore the tangential component of the flow is close to zero, resulting in the velocity direction frustration, and (ii) in the gap between pillars, where the flow velocity is lower (i.e., along the $y$-direction in Fig. 4). Since the particles preferably flow in the $x$-direction (as $v_x > v_y$, for the chosen flow infusion angle, $\gamma_{\mathrm{in}}$), they overcome the narrow gap in the $x$-direction but are typically clogged in the $y$-direction. For short pillars, the slope near the pillar base is small, allowing driven particles to pass through the gap by overcoming the potentials (resulting from the pillars with inclined surfaces). In this case all particles reach the other side of the DLD array (outlet), as indicated by the blue trajectories in Fig. 4, without clogging.

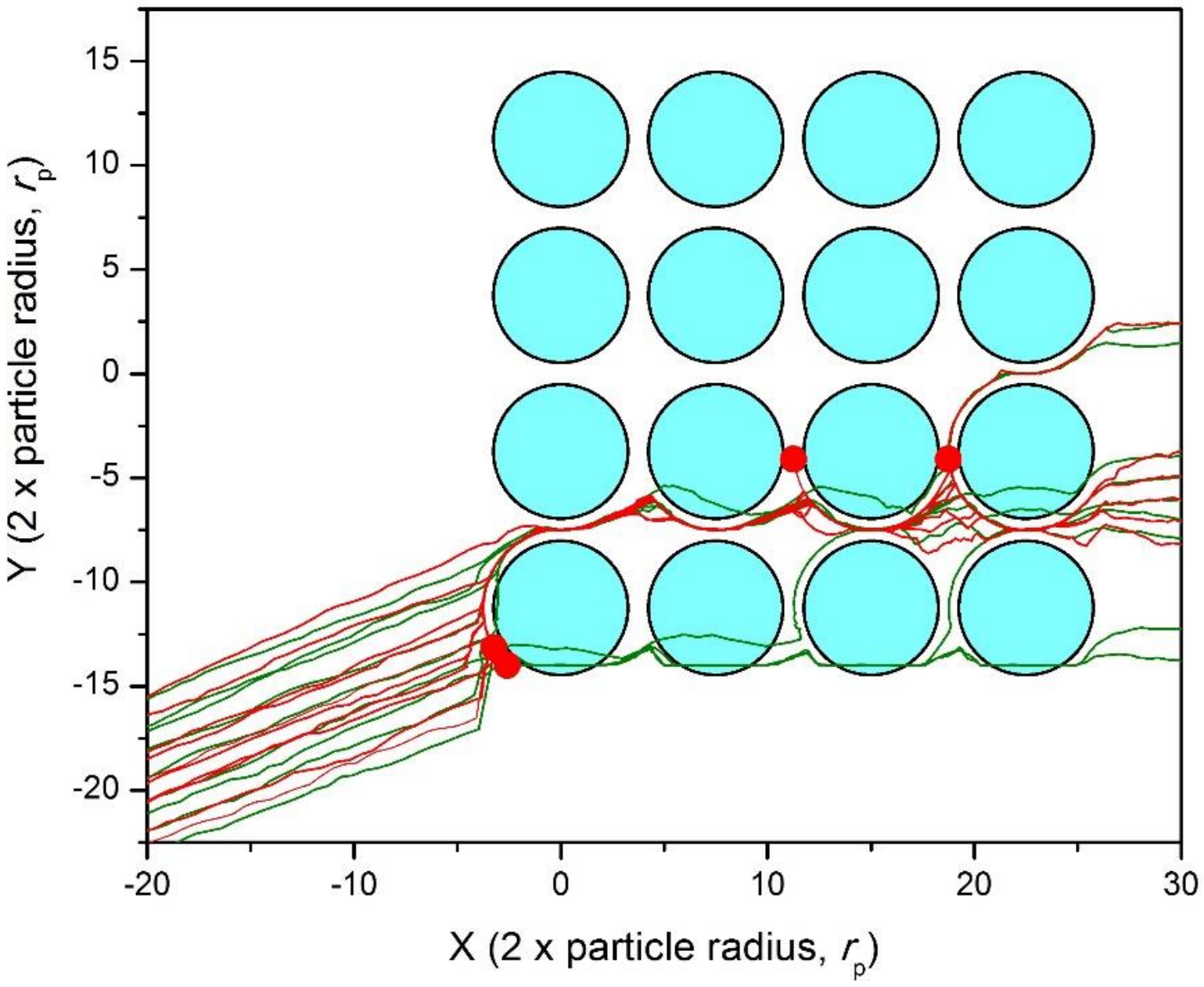

Fig. 4. The trajectories of particles with a diameter $2r_p = G + \delta$ driven through a DLD array of paraboloid-shaped pillars with the changing pillar strengths, $f_p = 10$ (“long” pillars) (shown by red lines) and 0.57 (“short” pillars) (shown by blue lines). The infusion angle is $\gamma_{in} = 14°$. Particle clogging locations are shown by red circles.

### *III.B. Truncated-cone pillars*

Next, we consider pillars in shape of truncated cones. The advantage of this shape is that it has a constant slope at any given height, that makes the dynamics of particles moving through a DLD array of such pillars more predictable and controllable. Once an optimal slope is identified, it will result in the same behavior of particles at any height, which is particularly important at high particle densities, when many particles may simultaneously climb the pillars (although we restrict ourselves by relatively low particle densities such that the particles remain on the surface when these are away from the pillars). We follow the same procedure as described above. Particles with a diameter slightly larger than the DLD gap, $2r_p = G + \delta$, are infused into the DLD device. Subsequently, the particle trajectories for long and short pillars are characterized for different pillar strength. The results for $f_p = 10$ (long pillars), $f_p = 1$ (intermediate height), and $f_p = 0.57$ (short pillars) are presented in Fig. 5.

A)

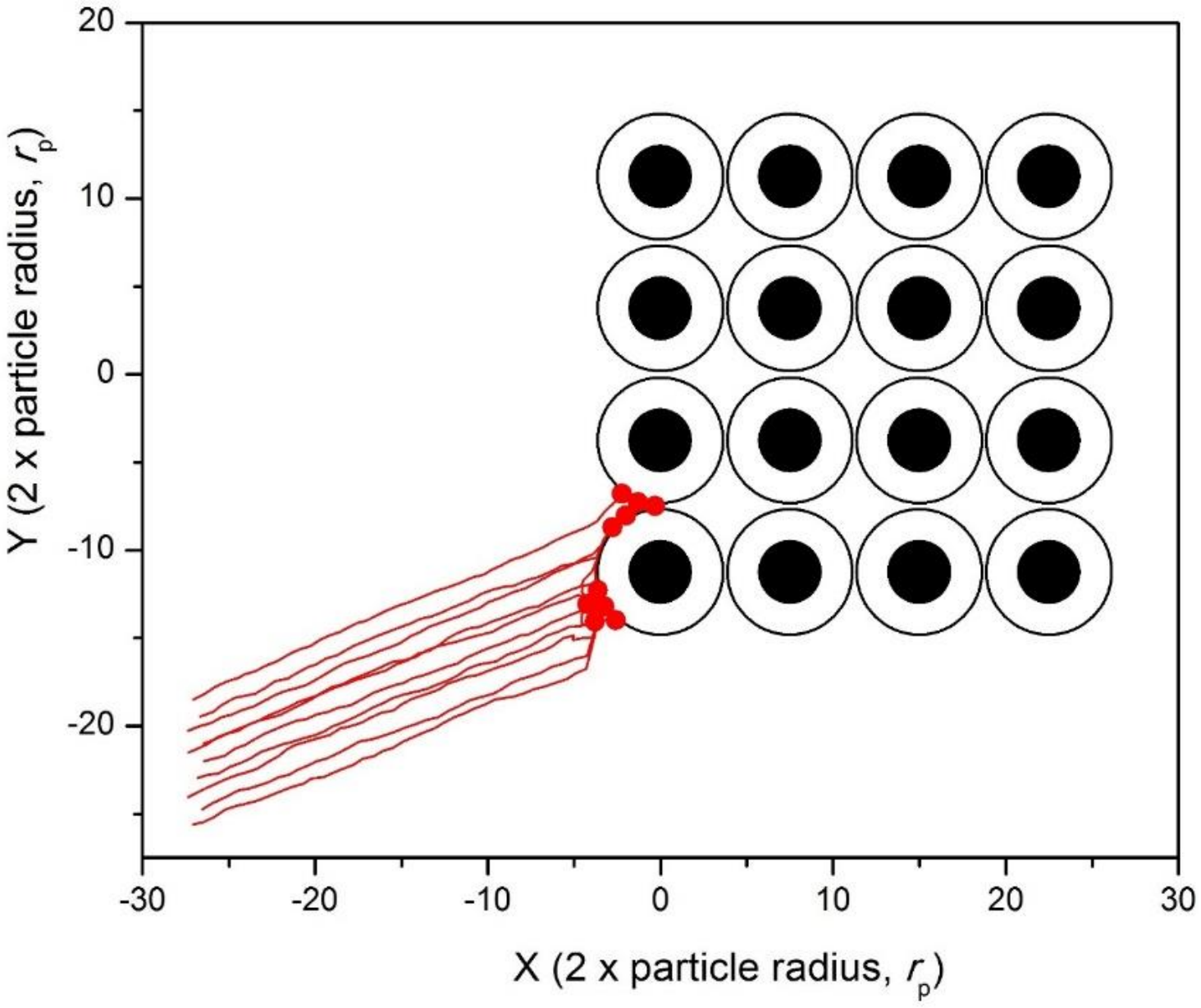

Y (2 x particle radius, $r_p$)
20
10
0
-10
-20
-30
-20
-10
0
10
20
30
X (2 x particle radius, $r_p$)

B)

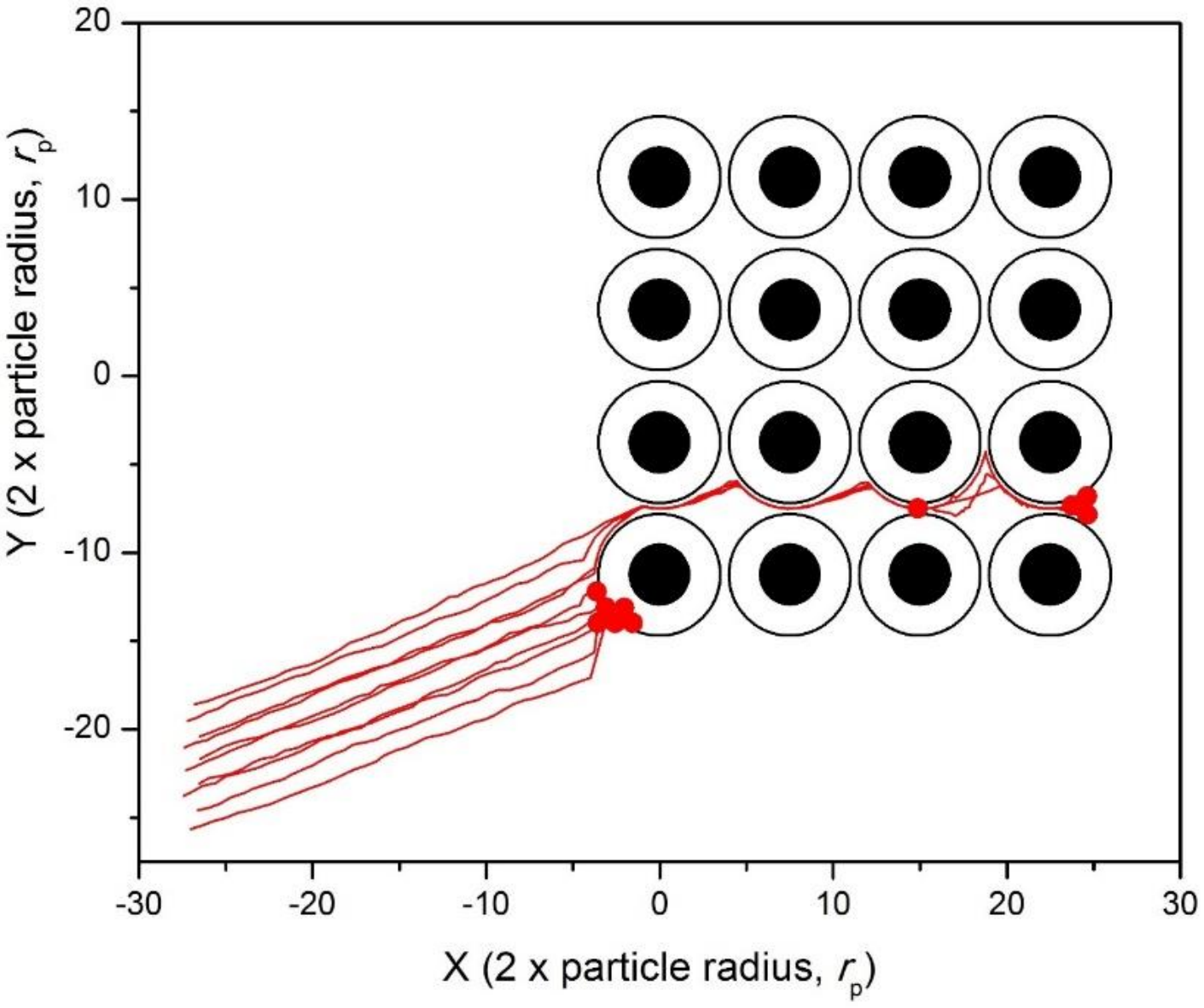

Y (2 x particle radius, $r_p$)
20
10
0
-10
-20
-30
-20
-10
0
10
20
30
X (2 x particle radius, $r_p$)

C)

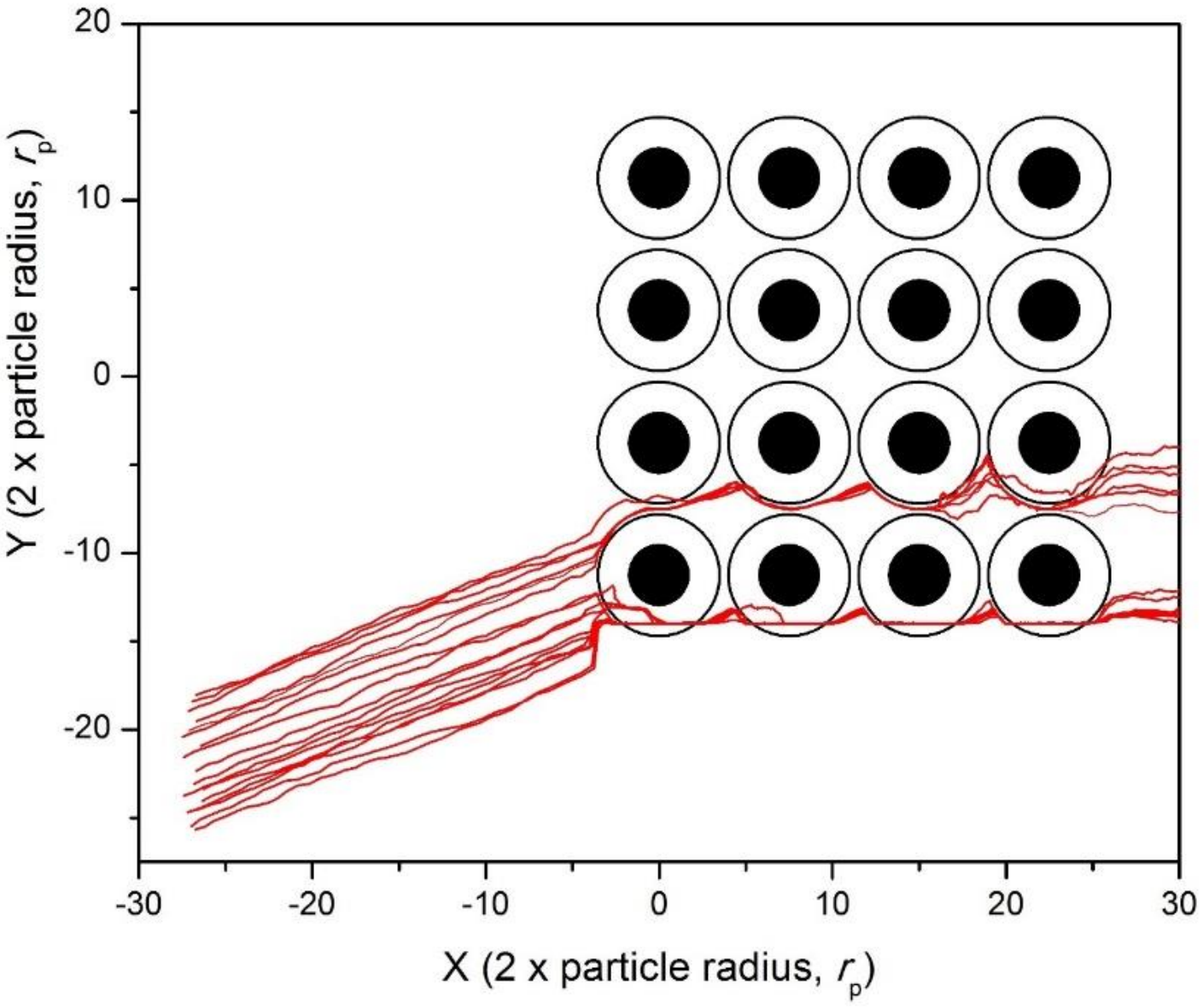

Fig. 5. The trajectories of particles with a diameter $2r_p = G + \delta$ driven through a DLD array in shape of truncated cones with changing pillar strengths: (A) $f_p = 10$ (“long” pillars), (B) 1 (intermediate height), and (C) 0.57 (“short” pillars). The infusion angle is $\gamma_{in} = 14^\circ$. Particle clogging locations (or final trajectory points in B) are shown by red circles. The pillars are shown by circles: the pillar bases are shown by large empty circles, the pillars tops are shown by smaller black circles.

As demonstrated in Fig. 5, the particle clogging in a DLD device can be significantly reduced (Fig. 5B) and completely removed (Fig. 5C) by replacing conventional cylinder-shaped pillars with truncated-cone pillars. Thus, for nearly cylindrical, long pillars, $f_p = 10$ (Fig. 5A), all injected particles are clogged. The clogging occurs at the same locations (at the front of the pillars and in the inter-pillar gaps) as described above for paraboloid-shaped pillars. For intermediate-height pillars, $f_p = 1$ (Fig. 5B), 70% of particles are clogged and 30% reach the end of the DLD array. Note that this represents a special case when the pillar strength is close to the driving force. The condition can be considered as a borderline situation, where particles are near the threshold between passing through the inter-pillar gaps or becoming clogged. Finally, for short pillars, $f_p = 0.57$ (Fig. 5C), the passage of particles through the DLD array is complete. All the infused particles reach the outlet of the DLD device, without clogging. In this manner, the arrays with higher (close to cylindrical) pillars blocked 100% of the injected particles, while the DLD array with pillars in shape of truncated cones exhibited a minimal risk of clogging. It is worth noting that using short truncated-cone pillars allowed us to eliminate not only clogging between the DLD pillar gaps but also sudden clogging that occurred in front of the pillars, where the flow direction becomes frustrated. This outcome is attributed to the inclined surface of the pillars near the pillar base, that reduces the frustration of the flow direction, by allowing particles to climb the potential hill.

### *III.C. Separation efficiency of a DLD array with modified pillars*

Thus, we showed that the proposed pillar modification enables a clogging-free particle motion through the DLD array. It is also clear, that the separation efficiency of the proposed device should remain the same as for arrays of cylindrical pillars. Indeed, these are larger particles that become clogged, and we showed that this clogging of larger particles is avoided. Smaller particles with a diameter smaller than the threshold, $d < D_c$, should freely pass through the array for the modified pillars same as for circular-cylindrical pillars. To verify this hypothesis, we performed “numerical experiments” with a system of large ($d > D_c$) and small particles ($d < D_c$). The results are presented in Fig. 6. To enable the zigzag mode and thus achieve a better separation efficiency, we increased the size of the pillar array to 8 x 8 and used polydisperse large particles with a diameter $d_l = 2r_p = (G + \delta) \pm 2\delta$, to model a realistic experimental situation. Smaller particles have a diameter $d_s = G/2$.

As follows from the results presented in Fig. 6, the proposed modified pillars prevent clogging without deterioration of the separation efficiency of the device.

A)

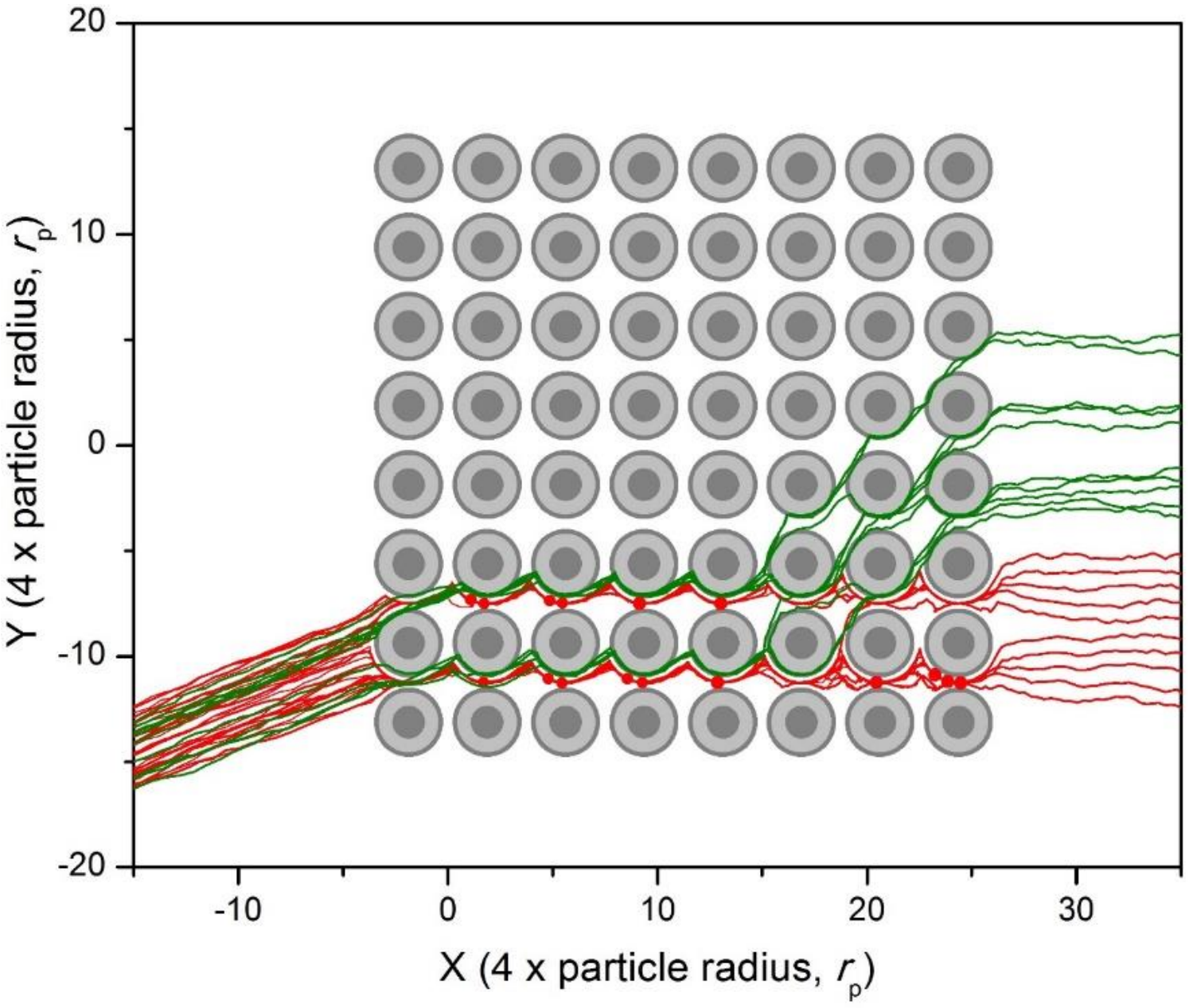

B)

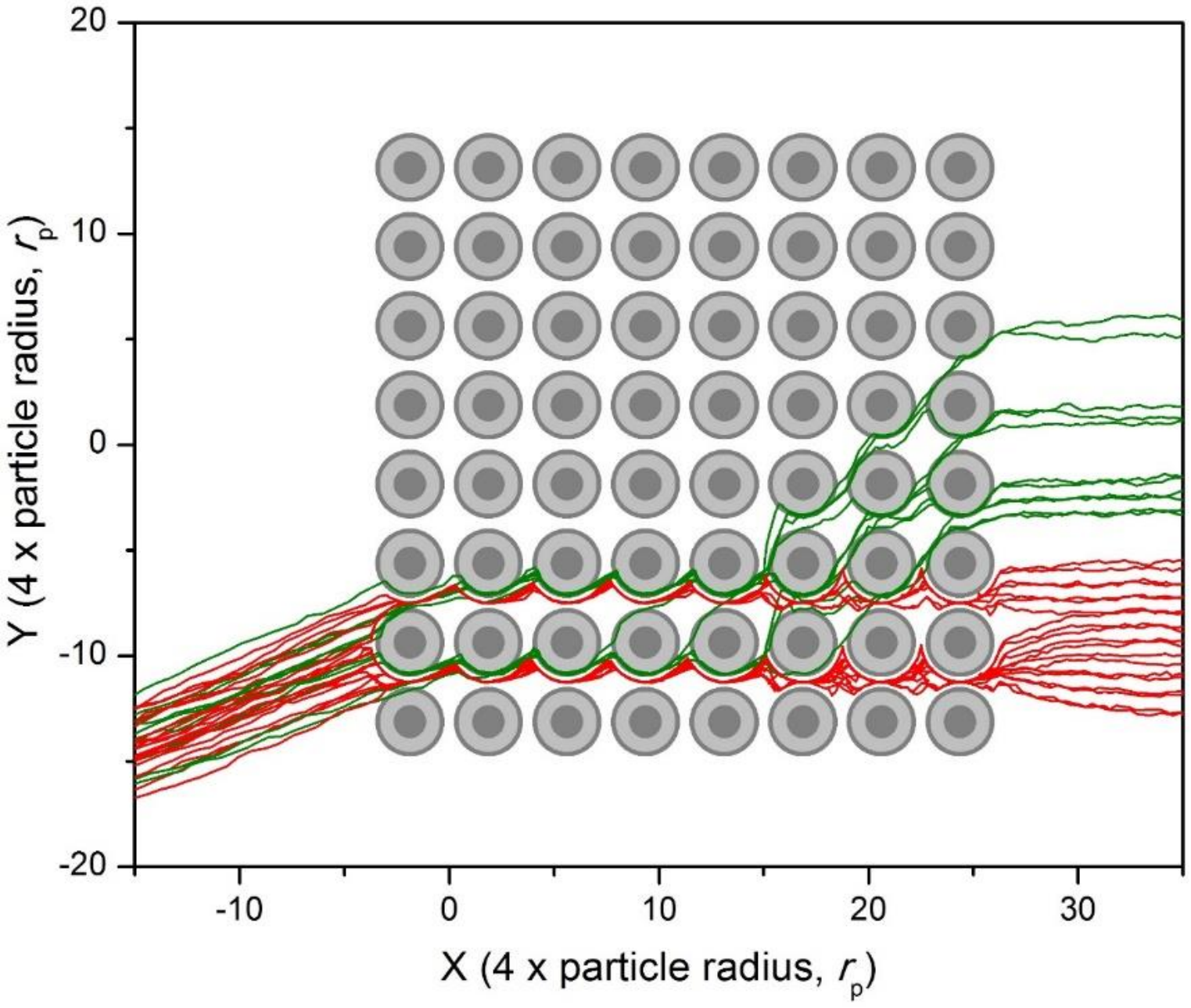

Fig. 6. The trajectories of large particles (trajectories shown by red lines) with a diameter $d_l = 2r_p = (G + \delta) \pm 2\delta$, and small particles (trajectories shown by green lines) with a dimeter $d_s = G/2$, driven through a DLD array in shape of truncated cones with changing pillar strengths: (A) $f_p = 5.0$ (“long” pillars) and (B) 1.0 (“short” pillars). The infusion angle is $\gamma_{in} = 14^\circ$. Particle clogging locations (or final trajectory points in B) are shown by red circles. The pillars are shown by circles: the pillar bases are shown by large gray circles, the pillars tops are shown by smaller dark-gray circles.

## IV. Conclusions

In this work, we proposed an approach to suppress and eventually completely avoid particle clogging in deterministic lateral displacement (DLD) arrays. Clogging remains a major issue when using DLD devices for particle separation. The proposed method implies using modified DLD pillars with a varying size along their height, instead of traditional cylindrical pillars. The effect of partial or total suppression of clogging has been demonstrated in simulations based on the numerical solution of the Langevin equations of motion for driven particles, for two modified-pillar realizations, including paraboloid and truncated cone-shaped pillars. Both designs demonstrated efficiency in suppressing clogging. Simultaneously, it was shown that the separation efficiency of the DLD devices was not affected by the pillar modification and remains as high as that of DLD devices with cylindrical pillars.

Further efforts will involve studying specific systems of interest, where the proposed method can be validated. A special focus will be on bio-applications that DLD devices are used for the separation of bio-cells and molecules (see, e.g., Ref.[49]). These applications imply special conditions and restrictions, including: (i) micro- to nanoscale objects, (ii) various shapes, including long bio-macromolecules, (iii) flexibility and surface properties of the target particles [50], (iv) aggregation risk, as well as (v) adsorption and fouling. In this first study, we considered these important systems and attempted to capture some of their key characteristics, such as particles softness (by introducing elastic particles with tunable softness that can be further explored, by changing the particle elastic coefficient), micro- and nanoscale particles (by considering rather finite-sized particles, suggesting technological solutions for pillar design). It is expected that, in the case of long particles, the key dimension will be their smallest diameter. This smaller diameter determines their clogging and unclogging properties; therefore, our conclusions are rather generic and can be considered for long “particles”. These research questions, however, are beyond the scope of the current research and will be addressed elsewhere.

## Acknowledgments

V. R. M. acknowledges the support of the Research Foundation-Flanders (FWO-Vl), Grant No. G029322N, and the VUB Research council (OZR) via Large Research Group funding, Grant No. BASGOA8.